# Instrumentation-Free Code Coverage for Embedded Control Firmware Using Virtual-Platform Traces

Accepted author manuscript follows.

# Instrumentation-Free Code Coverage for Embedded Control Firmware Using Virtual-Platform Traces

Yaduvir Singh
*Independent Researcher*
Dublin, CA, USA
yaduvir.singh@gmail.com

Nitin Arora
*Independent Researcher*
San Jose, CA, USA
aroraknitin@gmail.com

Ambuj Kumar
*Independent Researcher*
Fremont, CA, USA
ambujbansal@gmail.com

Atulkumar Gaikwad
*Independent Researcher*
Dublin, CA, USA
atul2387@gmail.com

***Abstract*—Embedded control firmware is often verified on virtual platforms before hardware is available, but standard code-coverage instrumentation can distort the memory layout and multiply simulation runs. This paper presents an instrumentation-free method that maps executed program-counter traces to the disassembly and line information of the same firmware image. The method merges traces from a 324-test regression and emits standard LCOV reports without modifying target code. On an anonymized case study, gcov instrumentation increased RAM use from 95,568 to 215,344 B, whereas trace collection preserved the original image and added 4.0% simulation time. For two instrumentable modules, trace-derived line coverage agreed with gcov on 99.3% of executable lines; the full regression mapped 148 million executed PCs with 12 unmapped addresses. The merged report covered 35.5% of 7,373 source lines and localized 89.8% of the uncovered lines to one subsystem. These results show that existing virtual-platform traces can provide practical line and function coverage when binary identity, trace completeness, and compiler effects are audited.**

***Index Terms—code coverage, embedded control firmware, execution trace, gcov, LCOV, virtual platform.***

## I. INTRODUCTION

Pre-silicon verification of embedded control firmware increasingly relies on virtual platforms that execute the production binary against simulated hardware. These environments expose functional defects early, but they also create a basic measurement problem: which source lines and functions did the regression actually execute? Conventional gcov instrumentation answers this question on a host, yet it changes the target image, consumes scarce RAM, and expects a filesystem on program exit.

Our first implementation adapted gcov to a simulated target by exporting counters through a harness. It worked, but full instrumentation more than doubled RAM use and forced the same test to run four times with different source subsets. The key observation behind this paper is that the virtual platform already records the evidence needed for coverage. A complete PC trace identifies the executed instructions, and the matching disassembly listing identifies their source lines and function entries. Joining these artifacts yields coverage without modifying the firmware.

The contribution is therefore a verification workflow rather than a new address decoder. Specifically, the paper: (1) quantifies the memory, scheduling, and tooling cost of gcov on a simulated embedded target; (2) defines an instrumentation-free PC-to-source merge that produces LCOV line and function records; (3) states trust conditions for optimized firmware and validates the method against gcov; and (4) demonstrates regression-scale processing, test-set prioritization, and coverage-gap localization on an anonymized embedded-control case study. The evaluation uses 324 tests and preserves only subsystem-level labels so that the discussion is independent of a particular product.

Section II positions the work, Section III quantifies the instrumentation problem, Section IV presents the method, Section V evaluates it, and Section VI discusses implications and limitations before Section VII concludes.

## II. BACKGROUND AND RELATED WORK

### *A. Instrumentation-Based Coverage*

GCC `--coverage` combines `-fprofile-arcs` and `-ftest-coverage`; it emits `.gcno` structure files at build time and `.gcda` counter files at run time [1], [2]. gcov, gcovr, and LCOV convert those files into line, function, and branch reports [1], [3], [4]. LLVM source-based coverage follows the same broad pattern: the compiler inserts counters and a runtime exports profile data [5]. On targets without a filesystem, the counters must be transferred through a console, shared memory, or a test harness. Zephyr documents a related RAM-resident gcov workflow for constrained targets [6].

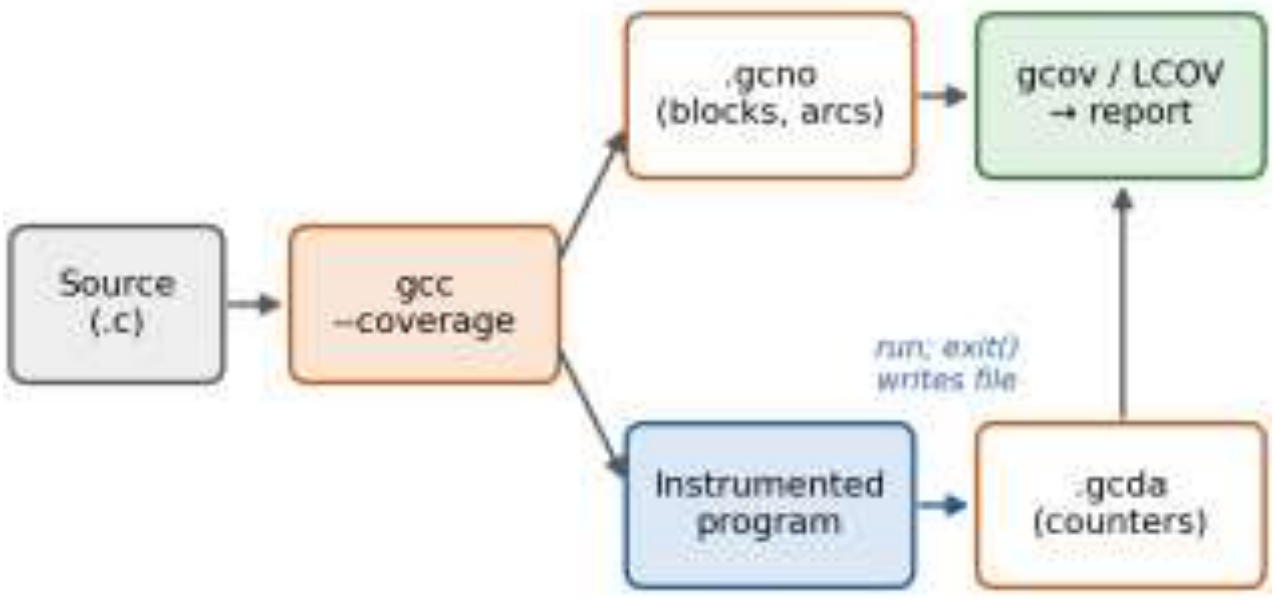

Fig. 1. Standard gcov flow on a host. Instrumentation adds counters to the program and writes .gcda data at exit.

### *B. Trace-Based Alternatives*

Dynamic binary instrumentation records execution without source-level gcov, but frameworks such as DynamoRIO primarily target host processes [7]. QEMU TCG plugins can observe guest execution at instruction granularity [8], and Renode can correlate execution traces with DWARF information to produce LCOV data [9]. On hardware, Intel Processor Trace and Arm CoreSight ETM provide compressed control-flow or instruction traces [10], [11]. Path-profiling work likewise shows that control-flow traces support fine-grained execution analysis [12]. Our method applies the same general PC-to-source principle to traces already archived by a cycle-accurate virtual-platform regression, then adds binary-identity checks, regression-scale merge, gcov cross-validation, and test-prioritization measurements. Recent embedded-systems research likewise examines non-intrusive trace coverage at integration-test level [13].

## III. Instrumentation Cost on a Simulated Target

### *A. Adapted gcov Flow*

Fig. 2 shows the adapted flow. The application and coverage runtime are linked into one image. During simulation, the runtime copies gcov counters to a simulator-visible RAM region; the harness dumps the region, a host decoder creates `.gcda` files, and gcov produces per-test reports that are merged across the regression. This solution required automated per-module builds, counter discovery in target RAM, a `.gcda` encoder/decoder, and a reliable end-of-test dump trigger.

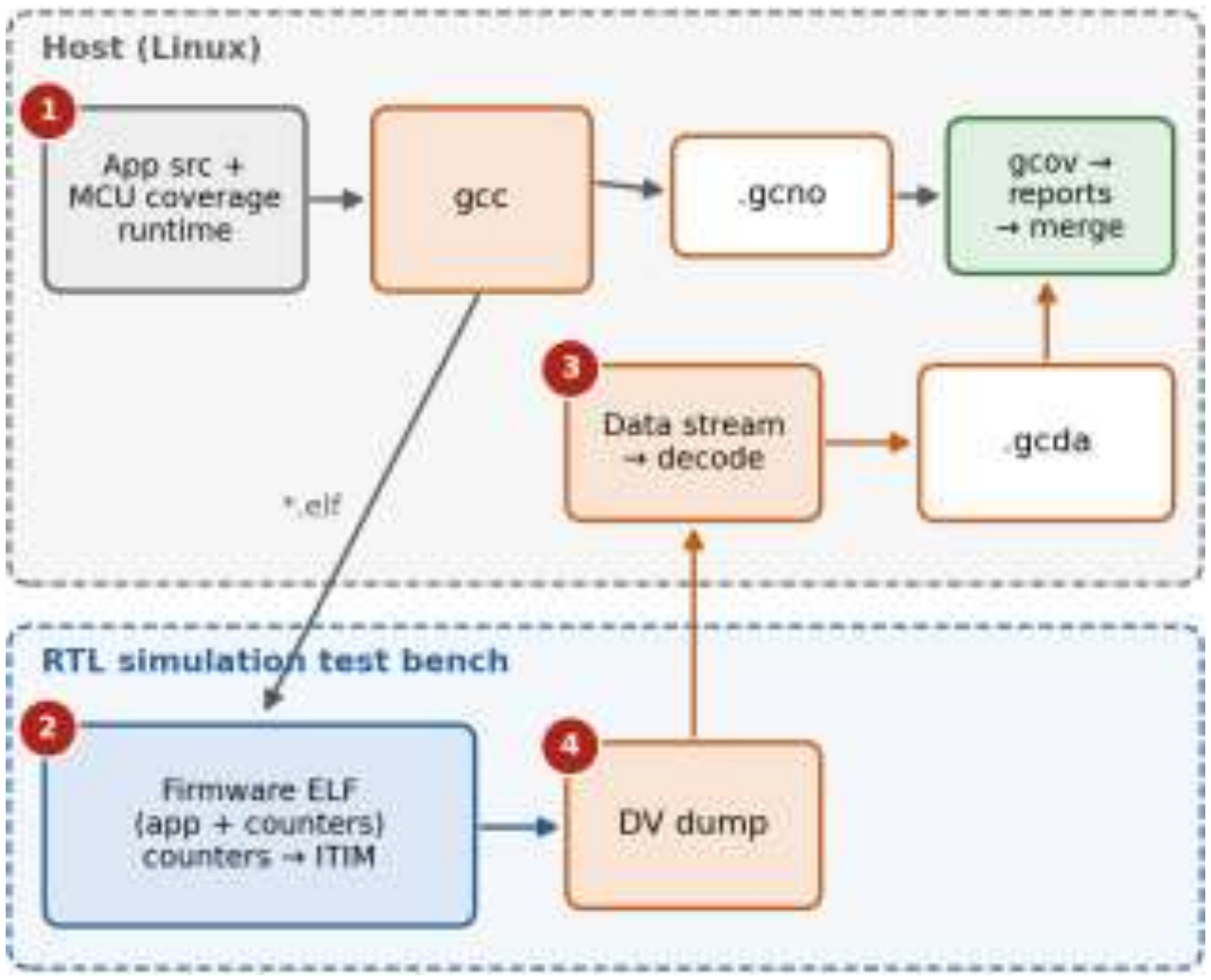

Fig. 2. Instrumented coverage on a simulated target. The numbered markers identify build, memory, decoding, and dump-control work.

### *B. Memory and Run Multiplication*

Table I quantifies the target-side cost. Full instrumentation increases RAM use by 125.3% and exceeds the 128-KB region. Instrumenting two modules fits, but full-program coverage must be split across multiple images. The 35,504-B headroom above the baseline cannot hold the 119,776-B increase, so at least four runs are required per test.

TABLE I. RAM Usage of the Firmware Image

| Configuration | RAM used (B) | Region | Used |
|---|---|---|---|
| No coverage (baseline) | 95,568 | 128 KB | 72.91% |
| All files instrumented | 215,344 | 256 KB | 82.15% |
| Two modules instrumented | 107,328 | 128 KB | 81.88% |

This run multiplication is more consequential than host post-processing because virtual-platform time dominates the verification budget. It also changes the binary under test. These costs motivate coverage from the unmodified execution trace.

## IV. Trace-Based Coverage Method

### *A. PC-to-Source Join*

The method requires three artifacts from the same build: the firmware image with line information, a disassembly listing, and one complete PC trace per test. The listing maps instruction addresses to source lines and identifies emitted function entries. A line is covered when any instruction mapped to it appears in the trace; an out-of-line function is covered when its entry address appears. Fig. 3 shows, for contrast, the instrumented counter flow that this method avoids.

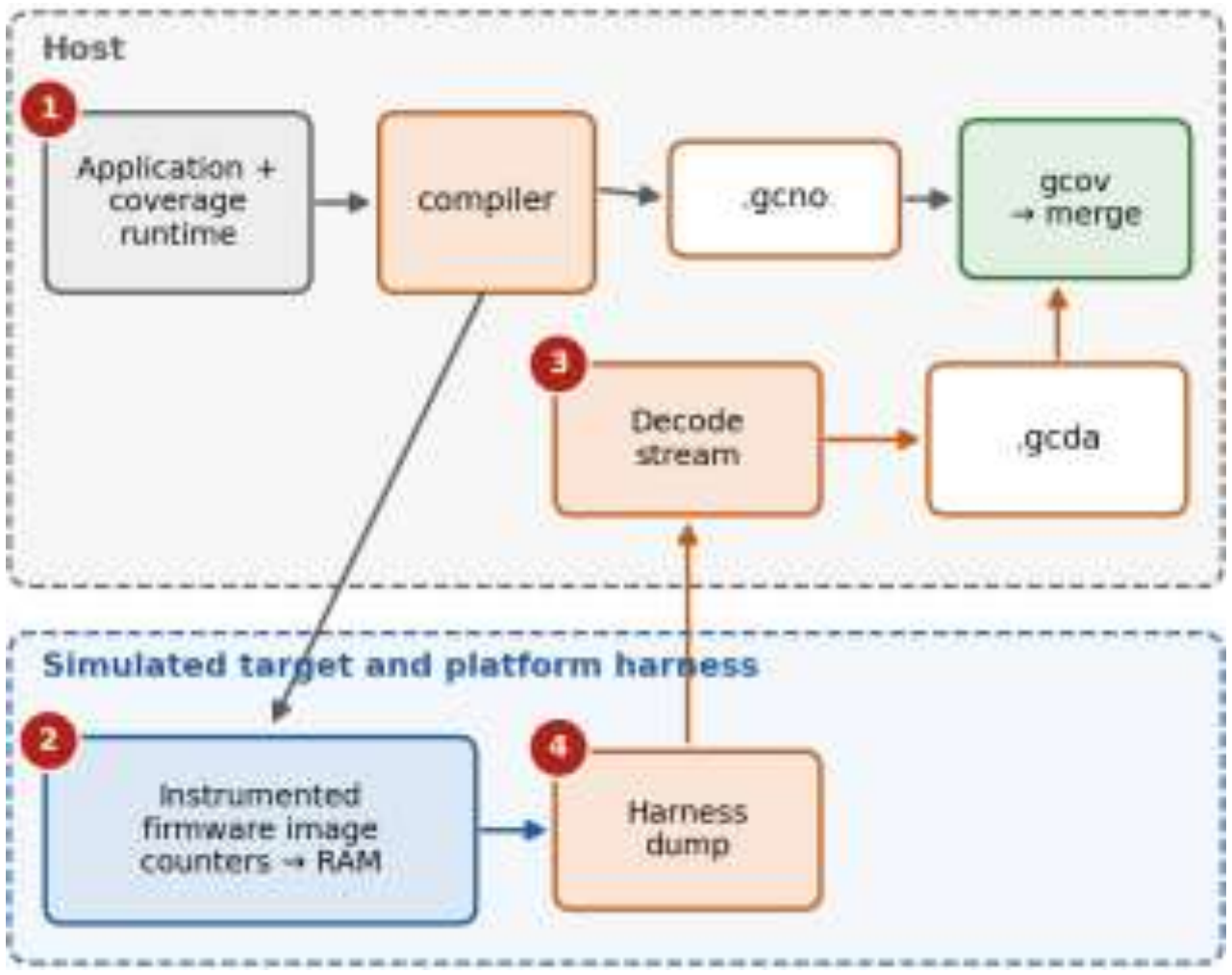

Fig. 3. Instrumented coverage flow on a simulated target. Counters held in target RAM are dumped by the platform harness, decoded into .gcda files, and merged with the .gcno files by gcov. Numbered markers identify the coverage runtime, in-RAM counters, stream decoder, and harness dump.

### *B. Merge and LCOV Generation*

The tool performs four operations (Fig. 4): parse the listing; count executed PCs per test; sum counts across tests; and emit LCOV line and function records. Trace merging is a set union for hit coverage, so ordering cannot reduce the result. Listing 1 shows the command-line interface.

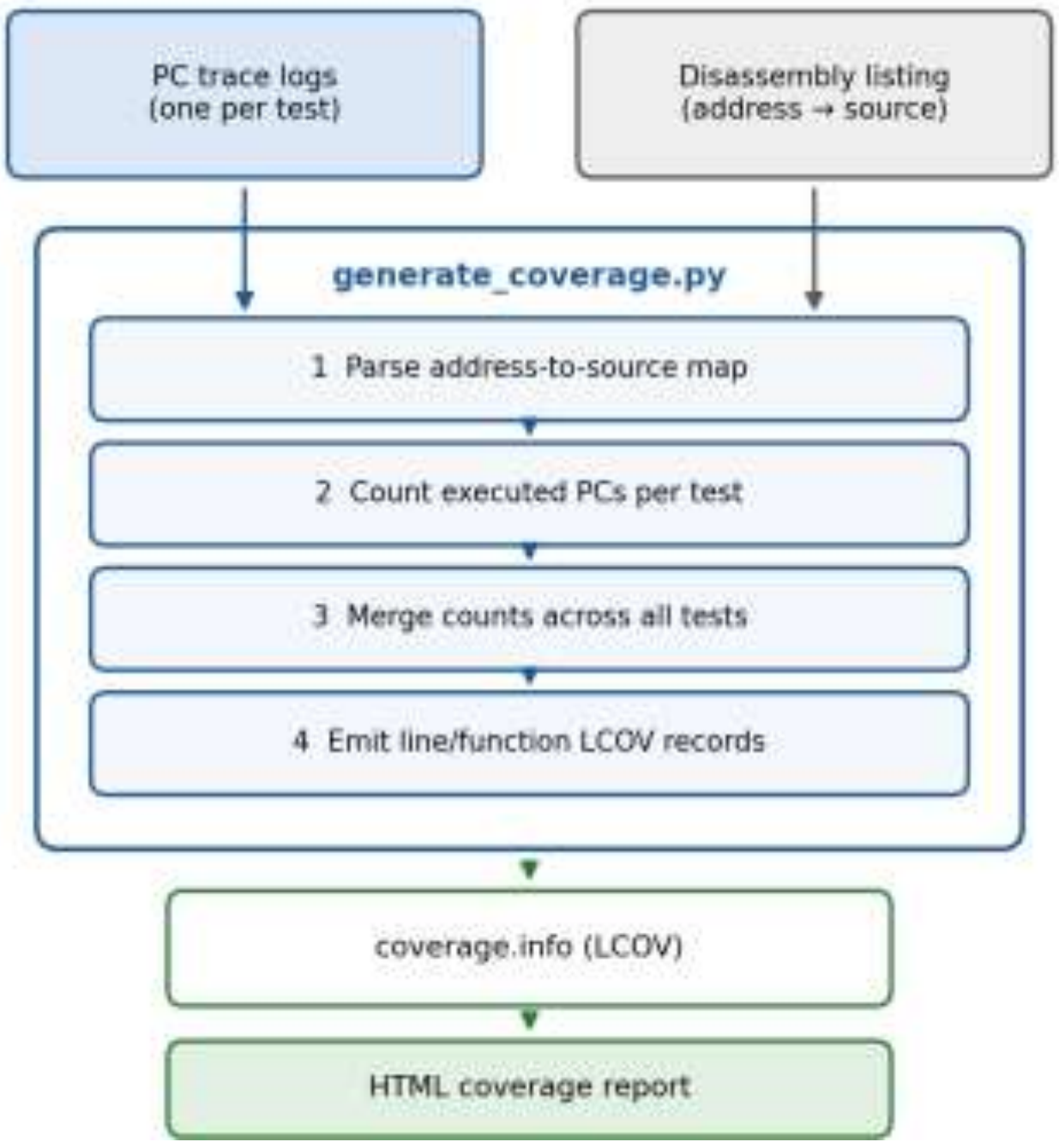

Fig. 4. Trace-processing pipeline. Only trace logs and a matching address-to-source listing are required.

```
python3 generate_coverage.py firmware.dis \
    test1.log.gz test2.log.gz test3.log.gz \
    --filter-path firmware/source
genhtml coverage.info \
    --output-directory coverage_html \
    --ignore-errors inconsistent,unsupported
```

Listing 1. Generating the merged tracefile and the HTML report.

### *C. Coverage Metrics and Trust Conditions*

Let $L$ be the source lines that generate code and $H$ the lines with at least one executed instruction. Let $F$ be emitted out-of-line functions and $F_{\text{hit}}$ those whose entry address is executed. Line coverage $LC$ and function coverage $FC$ are

$$LC = |H| / |L|, \quad FC = |F_{\text{hit}}| / |F|. \quad (1)$$

The mapping is trustworthy only when the listing and trace come from the same binary and the trace is complete. Mapping completeness, $\mu$, is the fraction of executed PCs found in the listing; $\mu$ close to one is necessary but does not by itself prove source-level equivalence. Optimization can merge or split line mappings, inlining can remove function entries, tail calls can bypass a conventional entry, and linker thunks can introduce non-source symbols. Assembly is excluded from the reported source-line totals because the current parser recognizes C/C++ line markers only. A header-order defect in the original function parser was corrected before the evaluation; line counts were unaffected. Related work further distinguishes reliable line coverage from the harder problem of recovering decisions and conditions after optimization [14].

Debug line tables are the principled source for PC-to-line mapping [15]. The present implementation consumes the equivalent information in the disassembly listing because that artifact is already produced by the verification build. Listing 2 shows the resulting LCOV subset. LLVM also documents how source-range mappings and execution counters are associated in instrumented coverage [16].

```
TN:firmware_trace
SF:<path>/isp_random_traffic/...
FN:468,CancelDMA
FN:587,CalcHWDivision
FN:638,Calc64Add
FN:687,Calc64MaskAdd
FNDA:0,CancelDMA
FNDA:0,CalcHWDivision
FNDA:23,Calc64Add
FNDA:2,Calc64MaskAdd
FNF:<found>   FNH:<hit>
DA:<line>,<count>   ...
LF:<found>    LH:<hit>
end_of_record
```

Listing 2. Excerpt of the generated LCOV tracefile (path shortened; angle brackets mark placeholders).

### *D. Implementation and Portability*

The implementation streams each compressed trace and maintains a count keyed by normalized instruction address; it does not retain every trace record in memory. A prebuilt address map resolves each PC to a source line and, when applicable, a function entry. Per-test counts may be retained for prioritization, whereas the merged LCOV report needs only cumulative counts. Path normalization is applied before filtering so that reproducible build roots do not create duplicate source records.

Table II gives the portability checklist. A build identifier or cryptographic hash should bind the image, listing, and trace configuration. Each run should include explicit start and end markers, and all unmapped PCs should be reported rather than silently discarded. These checks turn the method from an informal visualization into an auditable verification artifact.

TABLE II. Inputs and Audit Checks for Portable Use

| Artifact | Required property | Audit |
| --- | --- | --- |
| Firmware image | Same binary used for trace and listing | Build ID / hash |
| PC trace | Complete executed-PC stream | Run boundary; unmapped PCs |
| Line mapping | Addresses resolve to source lines | Debug/listing checksum |
| Source paths | Stable root and filters | Normalize and review exclusions |

## V. Evaluation

### *A. Questions and Setup*

The evaluation asks four questions: RQ1, does trace-derived coverage agree with gcov? RQ2, what target and host cost does it impose? RQ3, can the merged traces reduce the test set needed to reach a coverage target? RQ4, where are the remaining coverage gaps? RQ1 uses two modules that fit in RAM when instrumented and runs the same tests on instrumented and unmodified images. The full evaluation then merges 324 traces from the unmodified build. To avoid product-specific claims, source files and directories are reported as Module A/B and generic subsystem names.

### *B. RQ1: Agreement with gcov*

Table III compares executable-line results. Across 1,457 lines, 1,384 are covered by both methods, five only by the trace method, and five only by gcov, yielding 99.3% agreement and 99.6% precision and recall. Both module traces have $\mu = 1.000$. The ten disagreements are attributable to optimization (4), inlining (2), a tail call (1), a linker thunk (1), an assembly-mapping limitation (1), and one other case. On a separate optimized host stress suite, agreement is 99.65% with $\mu = 0.998$, which confirms that compiler transformations, not PC counting, dominate the residual differences.

TABLE III. Trace-to-gcov Agreement on Instrumentable Modules

| Metric | Module A | Module B | Combined |
| --- | --- | --- | --- |
| Executable lines | 842 | 615 | 1,457 |
| Covered by both methods | 798 | 586 | 1,384 |
| Covered by trace only | 3 | 2 | 5 |
| Covered by gcov only | 4 | 1 | 5 |
| Agreement | 99.2% | 99.5% | 99.3% |
| Precision | 99.6% | 99.7% | 99.6% |
| Recall | 99.5% | 99.8% | 99.6% |
| Mapping completeness ($\mu$) | 1.000 | 1.000 | 1.000 |

### *C. RQ2: Cost and Scale*

Table IV compares one representative test. Trace collection preserves the 95.6-KB image and adds 4.0% simulation time, whereas the fully instrumented image is 215.3 KB and runs 34.7% slower. The trace flow processes one run per test, while the full gcov flow requires four partial-instrumentation runs. Across the 324-test regression, the tool processes 2.7 GB (148 million PCs) in 72 s with 412 MB peak host memory; LCOV generation adds 11 s. Only 12 PCs are unmapped, which rounds to $\mu = 1.000$ at the reported precision.

TABLE IV. Per-Test Cost of the Coverage Flows

| Metric | Normal build | Trace-based | gcov build |
| --- | --- | --- | --- |
| Image size (KB) | 95.6 | 95.6 | 215.3 |
| SRAM usage (KB) | 95.6 | 95.6 | 215.3 |
| Simulation time / test (min) | 12.4 | 12.9 | 16.7 |
| Runtime overhead | 0% | +4.0% | +34.7% |
| Coverage data generated | N/A | 7.8 MB | 2.6 MB |
| Runs required / test | 1 | 1 | 4 |
| Post-processing time | N/A | 8.2 s | 41.5 s |

### *D. RQ3: Test Prioritization*

For each test, marginal gain is the number of source lines it covers that earlier tests do not. Greedy ordering repeatedly selects the test with the largest remaining gain, following the standard set-cover heuristic [17]. Table V shows that 96 tests reach 80% of the final coverage, compared with 204 in lexical order; all 324 tests are still needed to reproduce the complete union.

TABLE V. TESTS REQUIRED TO REACH A FRACTION OF FINAL COVERAGE

| Coverage target | Lexical order | Greedy order | Reduction |
| --- | --- | --- | --- |
| 80% of final coverage | 204 | 96 | 52.9% |
| 90% of final coverage | 258 | 142 | 45.0% |
| 95% of final coverage | 297 | 181 | 39.1% |
| 100% of final coverage | 324 | 324 | 0% |

## VI. COVERAGE GAPS, DISCUSSION, AND LIMITATIONS

### *A. Regression Coverage*

The merged regression covers 2,616 of 7,373 instrumentable C/C++ lines (35.5%) and 235 of 542 emitted functions (43.4%), as shown in Table VI. These percentages describe the analyzed tests, not the reachability of the firmware. Assembly is excluded until its line mapping is corrected.

TABLE VI. COVERAGE BY FIRMWARE SUBSYSTEM

| Directory | Lines hit/total | Line % | Func. hit/total | Func. % |
| --- | --- | --- | --- | --- |
| Shared | 90/179 | 50.3 | 16/27 | 59.3 |
| RT core | 50/67 | 74.6 | 5/9 | 55.6 |
| Core stack | 1803/6075 | 29.7 | 153/434 | 35.3 |
| IPC | 265/418 | 63.4 | 32/36 | 88.9 |
| Peripheral | 18/32 | 56.2 | 1/1 | 100.0 |
| Accelerator | 390/602 | 64.8 | 28/35 | 80.0 |
| Total | 2616/7373 | 35.5 | 235/542 | 43.4 |

### *B. Gap Localization*

The gap is highly concentrated (Fig. 5). The Core stack subsystem contains 4,272 of 4,757 uncovered lines (89.8%). Even perfect coverage of every other subsystem would raise the overall value only to 42.1%. Raising Core stack alone to 75% requires 2,754 additional covered lines and would lift the total to 72.8%. The report is therefore more useful as a localization tool than as a single pass/fail percentage.

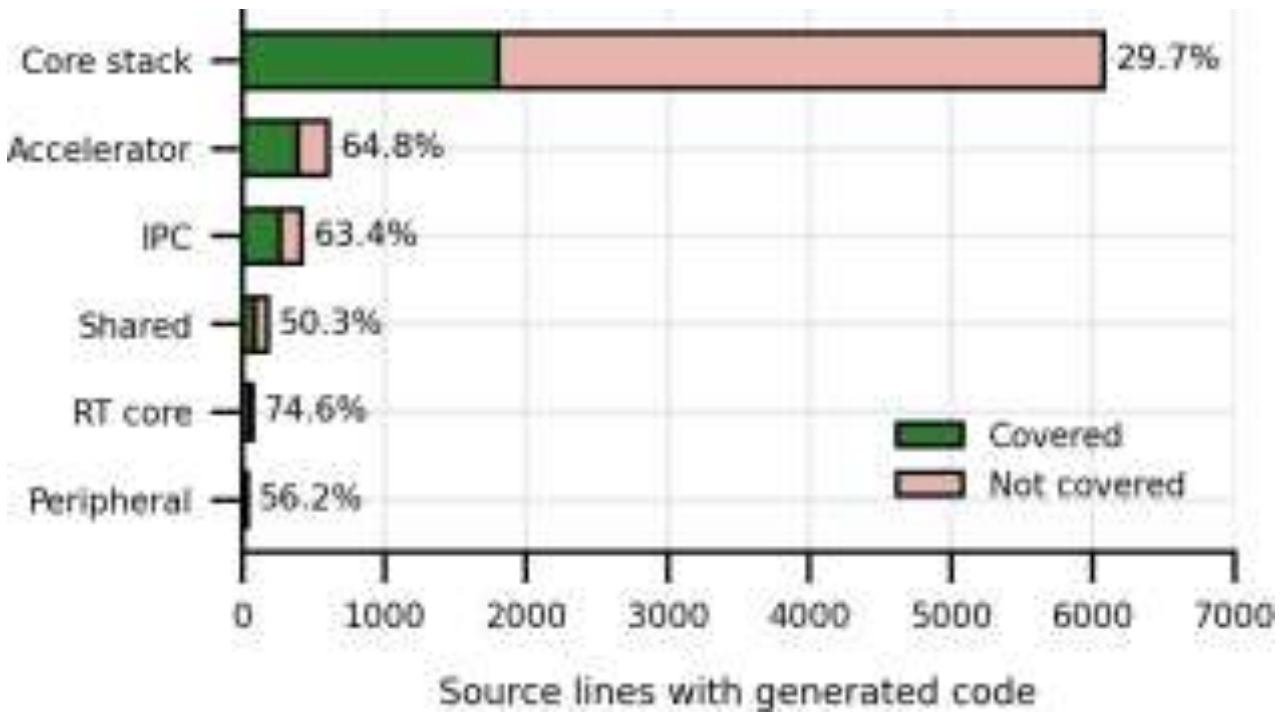

Fig. 5. Covered and uncovered lines by anonymized subsystem. Core stack contains 89.8% of all uncovered lines.

### *C. Engineering Implications*

The results suggest a staged use of coverage in embedded-control verification. First, continuous integration can generate a lightweight merged LCOV report from traces that are already retained for debug. Second, module owners can use the directory and file views to choose where new tests have the largest opportunity to add coverage. Third, marginal-gain ordering can provide a shorter confidence suite for rapid pre-checks, while the full regression remains the sign-off set because the last tests still contribute unique lines. This distinction prevents greedy selection from being misinterpreted as test removal.

The trace report should be treated as a build artifact. The binary identifier, listing checksum, source-root mapping, compiler version, optimization flags, and trace configuration should be stored with the LCOV file. A change in any of these inputs invalidates reuse of the address map. In a multi-core platform, traces must also retain core identity or use non-overlapping address spaces; otherwise identical virtual addresses from different processors can be merged incorrectly. Interrupt and exception-handler entries require the same treatment as ordinary functions, including any architecture-specific vector stubs.

### *D. Threats to Validity*

*Construct validity.* Line and function coverage measure execution, not correctness or requirements satisfaction. The comparison with gcov establishes agreement with a widely used structural metric, but it does not show that the tests assert the correct behavior. The method also omits MC/DC and currently omits assembly-source lines. It should therefore complement requirements-based tests, assertions, fault injection, and hardware coverage rather than replace them.

*Internal validity.* The principal risks are mismatched binaries, incomplete traces, and compiler-generated control flow. Binding the artifacts by build identifier and reporting every unmapped PC reduces the first two risks. The same-test comparison with gcov reduces measurement bias, while the taxonomy of the ten disagreements makes optimization and linker effects visible rather than hiding them in an aggregate percentage. The representative timing result should not be read as a universal simulator speedup; workloads with heavier trace I/O may show different overhead.

*External validity.* The numerical results come from one embedded-control firmware, one toolchain, and one virtual-platform environment. The workflow is portable only to environments that can produce a complete PC stream and line information for the exact image. QEMU, Renode, hardware trace, FPGA prototypes, and commercial simulation platforms differ in trace completeness, compression, and timing cost. Repeating the experiment on additional architectures and compilers is required before generalizing the measured 4.0% run-time overhead or 99.3% agreement.

*Reproducibility.* Product source and regression inputs cannot be published, so the paper reports anonymized subsystems and aggregate measurements. To permit independent reproduction of the method, the tool interface, LCOV schema, audit checks, and evaluation procedure are described without product identifiers. A public benchmark package with synthetic optimized, inlined, tail-called, and assembly cases is planned together with the corrected parser.

## VII. CONCLUSION

This paper presents an instrumentation-free coverage workflow for embedded control firmware executed on virtual platforms. The method joins existing PC traces with the matching build listing, merges a full regression, and emits standard LCOV reports without changing target code. In the case study, it avoids a 125.3% RAM increase and multi-run gcov scheduling, agrees with gcov on 99.3% of executable lines in the reference modules, and processes 148 million PCs from 324 tests with 12 unmapped addresses. The resulting report also exposes where verification effort matters: one subsystem accounts for 89.8% of the uncovered lines. The method is a practical fit when trace completeness and binary identity can be audited; future work will add assembly and branch mapping and repeat the evaluation on additional virtual platforms.